\documentclass[%
 reprint,
 amsmath,amssymb,
aps,
pra,
]{revtex4-2}

\usepackage{booktabs}
\usepackage{siunitx}
\usepackage{natbib}
\usepackage{svg}
\usepackage{graphicx}% Include figure files
\usepackage{dcolumn}% Align table columns on decimal point
\usepackage{bm}% bold math
\usepackage{isotope}
\begin{document}

\preprint{APS/123-QED}

\title{Resolving the photon recoil splitting in a thermal gas of calcium atoms}
% Manuscript Title:\\Resolution of recoil effects of the $^{1}\text{S}_{0} \, \rightarrow\,^{3}\text{P}_{1}$ transition in a calcium vapor cell

\author{Andreas Reuß}
    \email{areuss@uni-bonn.de}
\author{Simon Stellmer}
\affiliation{Physikalisches Institut, Universität Bonn, Nussallee 12, 53115 Bonn, Germany}

\date{\today}% It is always \today, today, but any date may be explicitly specified

\begin{abstract}
We report on the observation of the recoil splitting of the $4s^2 \,^{1}\text{S}_{0}\,\rightarrow\,4s4p\,^{3}\text{P}_{1}$ transition in neutral calcium in a hot atomic vapor cell. The recoil peaks could be resolved and the splitting measured to $\SI{23.1\pm0.7}{\kHz}$ with individual linewidths of 24\,kHz. These spectrally narrow features are used for long-term stabilization of the laser frequency. Further, isotope shifts between the four most abundant stable bosonic calcium isotopes are determined with an uncertainty of a few kHz, improving previous measurements by two orders of magnitude.
\end{abstract}

\maketitle

\section{Introduction}

Exactly 50 years ago, in 1976, John Hall, Christian Bordé, and Kiyoji Uehara of NIST devised an experiment to resolve, for the first time, the recoil doublet in the optical transition of an atom or molecule \cite{Hall1976}. Owing to the capabilities of that time, they used the $\SI{3390}{\nm}$ transition in the CH${}_4$ molecule for their studies. To reduce the transit-time broadening, they cooled the gas to cryogenic temperatures and employed laser beams of 11\,cm radius. This approach, merged with a 13-meter cell to accumulate a sufficiently large column density, allowed them to clearly observe the $\SI{2.15}{\kHz}$ recoil splitting. The authors begin their Letter by stating that ``\textit{the smallness of that frequency splitting may provide an ultimate natural challenge to the techniques of saturated-absorption spectroscopy}'', and close their work by suggesting to use the $\SI{657}{\nm}$ transition in calcium to obtain ``\textit{a measure of $h/M$ in frequency units}''.
Some years later, the recoil splitting was also observed in Ramsey spectroscopy of transversely cold atomic beams \cite{Barger1979}, as well as in laser-cooled atoms, such as calcium \cite{Fortier2006}.

Let us consider the classical scheme of saturated absorption spectroscopy, where two counter-propagating laser beams allow to overcome the Doppler broadening of typically a few GHz. Only atoms in a velocity class near zero contribute to the signal, often referred to as the Lamb dip. Absorption and emission of a photon are accompanied by a small momentum transfer $\hbar k$, which perturbs the resonance frequency $\nu_0$. This photon recoil splits the resonance into two features with frequencies $\nu_{\text{abs}} = \nu_0 + \nu_{\text{rec}}/2$ and  $\nu_{\text{stim}} = \nu_0 - \nu_{\text{rec}}/2$. These are separated by the specific recoil splitting frequency  $\nu_{\text{rec}} = h\,\nu_0^2 /(c^2 M)$, where $c$ is the speed of light in vacuum, $h$ is Planck's constant, and $M$ is the mass of the atom \cite{Hall1976,Demtröder2015,Barger1979,Wilpers2007}. This splitting is typically on the order of 10\,kHz.
%\nu_{\text{rec}} =\hbar k_0^2/(2\pi M)
%\qquad(= \SI{23.1}{\kHz}\text{ for }\SI{657.3}{\nm})

Here, we return to the challenge of observing the recoil splitting in a thermal atomic vapor. We choose the $\SI{657}{\nm}$ ${}^1\rm S_0 - {}^3P_1$ intercombination line in calcium for our work, where the recoil splitting amounts to about $23\,$kHz, significantly larger than the natural linewidth of $\Gamma_0=2\pi \times 370\,{\rm Hz}$.

In many approaches to precision spectroscopy, accurate modeling of the lineshape is crucially important to determine the position of the unperturbed resonance. The ability to resolve the recoil splitting eases the lineshape modeling and thus reduces systematic uncertainties. Here, we employ the spectrally narrow recoil features to stabilize the frequency of a laser to the atomic resonance, and we measure isotope shifts of the $\rm {}^1S_0 - {}^3P_1$ transition for \isotope[42]{Ca}, \isotope[44]{Ca}, and \isotope[48]{Ca} relative to \isotope[40]{Ca}, improving on the uncertainty of previous measurements by two orders of magnitude.

\section{Experimental setup}

A diode laser (Toptica DL pro) at $\SI{657}{\nm}$ is employed as the laser source. A highly stable reference cavity (Menlo Systems, ORC-Cubic) is utilized to pre-stabilize the laser frequency and to narrow its linewidth, using the standard Pound-Drever-Hall locking scheme \cite{Black2001}. 

%picture of setup
\begin{figure*}[ht]
   \centering
   \includegraphics[width=1.0\hsize]{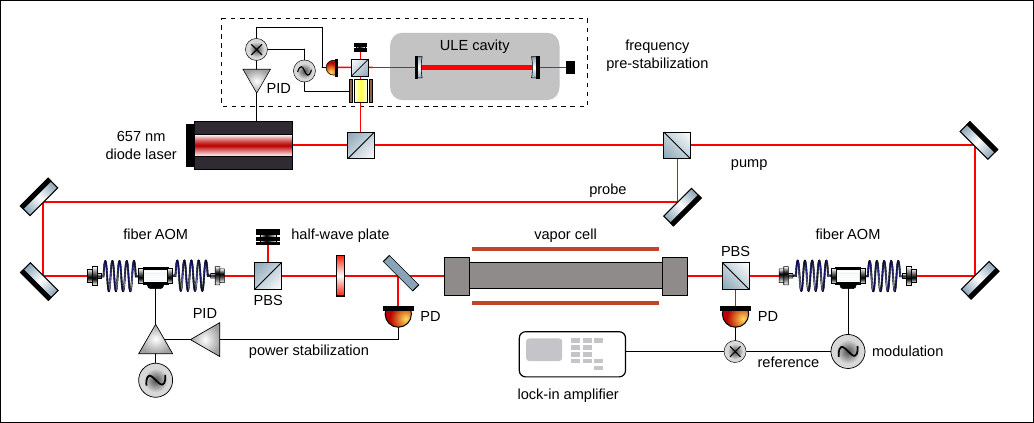}
      \caption{Sketch of the optical setup for saturated absorption spectroscopy used in this study. PBS: polarizing beamsplitter; PD: photo diode; PID: proportional–integral–derivative controller; AOM: acousto-optical modulator; ULE: ultra-low expansion .}
         \label{fig1}
\end{figure*}

Two branches are derived from the laser source, namely the probe and the pump beam for the saturated absorption spectroscopy setup; see Fig.~\ref{fig1} for a diagram. Each branch is launched into a fiber-coupled acousto-optical modulator (AOM). These AOMs will later be used to scan the laser frequency across the atomic resonance. The power of the beams is stabilized, with a bandwidth of 50\,kHz, through the RF power sent to the AOMs.

The AOM of the pump beam is driven at a radio frequency of $\SI{189}{\MHz}$, while the probe AOM operates at $\SI{191}{\MHz}$, to avoid interference effects at a frequency smaller than the atoms' natural linewidth. A lock-in amplification scheme is used to improve the signal-to-noise ratio (S/N). We modulate the amplitude of the pump beam at a frequency of $\SI{4}{\kHz}$, where the spectral density of the intensity noise is the lowest. In this way, the saturated absorption signal in the probe beam is modulated at this frequency \cite{Demtröder2015, Röser2024}.

The pump and probe beams are coupled out of their respective fibers and carefully collimated to a Gaussian beam waist of $w=14(1)\,$mm. We use 2-inch optics throughout, and irises with clear apertures of $30\,$mm are used to constrain the beam profile. The pump beam is p-polarized, and the probe beam is s-polarized.

Both beams are then sent through the vapor cell in counter-propagating directions, and carefully aligned to be collinear. After passage through the cell, the s-polarized probe beam is reflected on a polarizing beamsplitter (PBS) and focused onto a photodiode. The signal is amplified by a low-noise transimpedance amplifier (FEMTO DHPCA-100) and fed into a lock-in amplifier (Zurich Instruments HF2LI), where the signal is demodulated at the 4\,kHz modulation frequency and filtered by a $\SI{50}{\mHz}$ low-pass filter. 

The spectroscopy cell is a $\SI{2}{\m}$ long stainless steel pipe with an inner diameter of 63\,mm, which is loaded with $\SI{5}{\g}$ of dendritic calcium and then heated by resistive heating wires to $\SI{440\pm2}{\celsius}$. The end sections of the pipe are water-cooled to allow calcium vapor to settle on the walls. The pipe is capped by CF40 viewports, formed by wedged AR-coated windows with a clear aperture of 30\,mm. The windows are heated to $\SI{80}{\celsius}$ to enhance desorption of calcium atoms.

The excited $^{3}\text{P}_{1}$ state has a total angular momentum of $J = 1$, such that the $^{1}\text{S}_{0} \, \rightarrow\,^{3}\text{P}_{1}$ transition decomposes into three components of $\Delta m_J = 0, \pm 1$ in the presence of a magnetic field. Large coils around the cell generate a homogeneous magnetic field of $3.70(1)\,$G (roughly ten times the Earth's magnetic field) across the length of the cell. In this field, the $\Delta m_J = \pm 1$ components experience a frequency shift of about $8\,$MHz, much larger than any shift or broadening of the  $m_J = 0 \rightarrow m_{J'}=0$ transition that we focus on in this study.

At a temperature of $\SI{440}{\celsius}$, the partial pressure of the calcium vapor is $P_{\text{Ca}} \simeq 6\times10^{-5}\,$mbar \cite{Honig1969,Alcock1984}, and the density is $n \simeq 6\times 10^{11}\,\si{\cm^{-3}}$. For the first studies described below, we can take advantage of the fact that calcium possesses a dominant isotope, $^{40}\text{Ca}$, with a natural abundance of $96.941\%$ \cite{de_Laeter2003}. The natural absorption cross section $\sigma_0 = 3\lambda^2 /2\pi$ is reduced to an effective cross section through the large Doppler width, $\sigma_{\rm eff} = \sigma_0 \Gamma_0 \lambda \sqrt{M/32\pi k_BT}$. Given our experimental parameters, the absorption length $ L_{\text{abs}} = 1 / (n\sigma_{\text{eff}})$ is about $20\,$meters. Although a somewhat shorter absorption length would be desirable \cite{Erickson2005}, higher temperatures and vapor pressures have not proven to be beneficial and eventually led to coating of the viewports.

To mitigate coating of the viewports, the cell is filled with a buffer gas, where we use argon at a pressure of $\sim 1 \times10^{-4}\,$mbar. At this pressure, the mean free path for Ca-Ar collisions is $\SI{1.3\pm 0.5}{\m}$. This value is chosen to be much larger than the beam diameter to not contribute to transit-time broadening (see below). At the same time, it is smaller than the length of the cell such that hot calcium atoms collide with argon atoms and are deflected to the cold walls of the pipe. Experimentally, this pressure has proven to be a good compromise, where the line broadening due to Ca-Ar collisions remains below $\SI{1}{\kHz}$, and the cell can be used for many months without coating of the viewports.

In early stages of the experiment, we also used in-vacuum heated windows to protect the viewports from coating, which however introduced multiple issues. The maximum window temperature we could achieve was about 400$\,^{\circ}$C, which turned out to be insufficient to prevent permanent adsorption of calcium atoms and the formation of a reflective coating on these windows. The copper wires exposed to the hot and reactive calcium vapor experienced rapid corrosion. Lastly, the two windows introduced substantial etaloning, and we finally decided to abandon this approach.

It is insightful to briefly discuss another quantity here, namely the gas volume required to obtain a certain linewidth $\Gamma_{\rm obs}$ in conventional Doppler-free spectroscopy. When limited by transit-time broadening, $\Gamma_{\rm obs}$ scales inversely proportional to the beam waist $w$. Similarly, when limited by collisional broadening, a dilute gas is required, and $\Gamma_{\rm obs}$ also scales inversely proportional to the absorption length $L_{\rm abs}$. In total, the gas volume required for spectroscopy scales as $V = \pi w^2 L_{\rm abs} \sim \Gamma^{-3}_{\rm obs}$. In Doppler-free spectroscopy of a few-MHz wide transition (\textit{e.g.}, a D2 line in an alkali atom), a mildly focused laser beam with a waist $w_0$ of $100\,\mu$m might be used, covering a volume of order $V=2\pi^2w_0^4/\lambda$, which is about 2\,\textmu L. By contrast, the spectroscopy volume used in this work is six orders of magnitude larger, about 2\,L, and allowed us to reach $\Gamma_{\rm obs}\approx 24\,$kHz. From this scaling, it becomes immediately clear that prohibitively large gas chambers would be required to obtain substantially smaller linewidths. Over the past 50 years, cryogenic \cite{Hall1976}, transversely cold, and laser-cooled samples have opened the pathway to much smaller linewidths.

\section{The recoil splitting}

% transit-time broadening
In the study described here, transit-time broadening is the dominant broadening mechanism: the limited interaction time of the atoms with the light fields induces Fourier broadening of the line. This effect is inversely proportional to the width of a Gaussian beam and broadens the line to
\begin{equation}
    \Delta \nu = \frac{2\sqrt{2\ln(2)}}{2\pi} \cdot \frac{\langle v \rangle}{w},
    \label{eqn.1}
\end{equation}
where $\langle v \rangle=\sqrt{3k_BT/M}$ is the rms velocity of the atomic vapor and $w$ is the waist of the Gaussian beam \cite{Demtröder2008}. We verified this scaling by choosing different beam waists, eventually limited by the free aperture of the vacuum cell viewports of 30\,mm.

The saturation intensity \cite{Foot2005} is given by $I_{\text{sat}} = 2\pi^2  hc \Gamma_0/(3\lambda^3)$, with $\Gamma_0 = 2\pi \times 370\,$Hz. With this value, the saturation intensity turns out as $I_{\text{sat}} \simeq \SI{0.17}{\mu\W/\cm^2}$.

We vary the power of the pump and probe beams and find an optimum in the S/N for $s_{\text{pump}} \approx650$ and $s_{\text{probe}} \approx 520$, where the saturation parameter $s$ is defined as $s = I/I_{\text{sat}}$ \cite{Demtröder2015}. At $s = 650$, power broadening increases the linewidth to about 9\,kHz.

%picture of recoil splitting
\begin{figure}[t]
  \centering
   \includegraphics[width=\hsize]{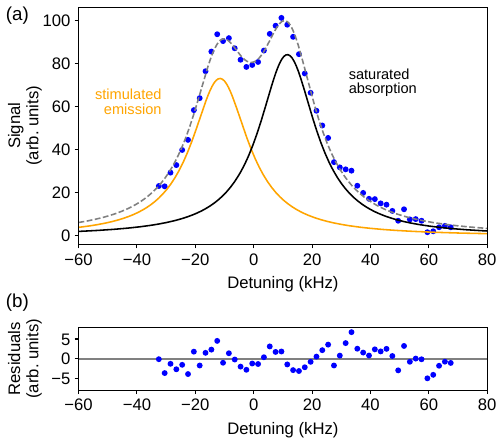}
      \caption{Resolved recoil splitting on the 657-nm transition. (a) The sum of two Lorentzian peak functions (dashed grey curve) for the stimulated emission (orange) and saturated absorption (black) peaks, fitted to the data (blue), along with a constant offset. (b) Residuals of the fit.}
         \label{fig2}
   \end{figure}

% Observation of the recoil splitting
Sufficient reduction of the transit broadening allowed us to resolve the recoil splitting; see Fig.~\ref{fig2}.
To our knowledge, this is the first observation of the recoil splitting of the calcium intercombination line in a thermal vapor cell. We fit Lorentzian lines to the data to obtain the amplitudes, linewidths, and positions of the stimulated emission peak and the saturated absorption peak. The individual linewidths of both peaks are $\Delta\nu = \SI{23.7\pm0.8}{\kHz}$. This values agrees well with the transit time broadening (about 18\,kHz) and the power broadening (about 9\,kHz) added in quadratures.

The observed recoil splitting is \SI{23.1\pm0.7}{\kHz}, which is in excellent agreement with the calculated value of $\nu_{\rm rec}= h\,\nu_0^2 /(c^2 M)=\SI{23.10}{\kHz}$. Note that both the transition frequency
$\nu_0 = \SI{455\,986\,240\,494\,135.8\pm3.4}{Hz}$ \cite{Wilpers2007} and the mass of the \isotope[40]{Ca} atom, $M=
 \SI{39.962\,590\,851\pm0.0 00000022}{\text{u}}$ \cite{Wang2021}, are known with very low uncertainty; $h$ and $c$ are defined exactly.

%NIST says 39.962 590 863(22) u

%6.62607E-34*455.986E12*455.986E12/(2.99792E8*2.99792E8*40*1.6726E-27)
%(6.635944342 \pm 0.00000004) \cdot 10^{-26}\,kg
%the exact value of $6.62607015 \times 10^{-34}$\,J\,s for Planck's constant $h$, the exact value of $299\,792\,458$\,m/s for the speed of light $c$,

% Asymmetry in the two peaks
The heights of the two peaks are unequal, which has also been observed and explained in other studies \cite{Hu2022,Barger1979}. In our experiment, the ratio of peak heights is 1.15, where the saturated absorption peak is the higher one. We probe the impact of beam intensities on the imbalance of the peak heights by taking a number of scans with different combinations of the saturation parameter for the pump and probe beams. Specifically, we choose $s_{\rm pump}=(460, 780, 1500)$ and $s_{\rm probe}=(325, 520, 780)$ and determine the ratio of the peak heights for all nine combinations. The uncertainty of each individual measurement is about $3\%$, and all nine measurements agree within their uncertainties. We conclude that this ratio is insensitive to variations in the intensity of the pump and probe beams, at least up to $s\approx1500$. This is an important finding when the recoil doublet is to be used as a frequency reference. 

% Absolute frequency and discussion of other possible shifts
The relative uncertainty and reproducibility in the determination of the peak positions, relative to the reference cavity, are dominated by the statistical error of the fit, which ranges from about 100\,Hz for \isotope[40]{Ca} to about 500\,Hz for the less abundant isotopes. The linear drift of the reference cavity is about 400\,mHz/s and is corrected for.

The second-order Doppler effect causes a shift of $\Delta\nu_{\text{2nd}} = -\nu_0 \langle v^2 \rangle /(2c^2) \approx -0.75\,{\rm kHz}$, where $\langle v^2 \rangle = 2 k_B T/M$, as only atoms with negligible velocity along the beam contribute to the signal. Similarly, the second-order Zeeman shift is less than $\SI{10}{\Hz}$ for our magnetic field of $3.70(1)\,$G \cite{Degenhardt2005}.

\section{Stabilizing a laser to the atomic resonance}

The absolute frequency of the 657-nm transition in calcium was determined some time ago \cite{Wilpers2007}, and beam clocks based on a Ramsey-Bordé interferometer scheme have been developed as compact frequency references \cite{Olson2019}. We suggest that a comparably simple setup as described here can be used to establish an absolute optical frequency reference with an inaccuracy at the level of $10^{-12}$ and an instability approaching $1\times10^{-14}$ after a few hours of integration.

The laser is pre-stabilized to the reference cavity, which drifts steadily by 400\,mHz/s. Knowing the lineshape of the atomic resonance (Fig.~\ref{fig2}), we interrogate the atoms at two frequencies, symmetric left and right of the resonance, about 40\,kHz apart, in an alternating pattern. At these positions, the slope of the resonance curve is the steepest. We interrogate the atoms for 100\,s at each frequency and calculate the difference between these two values. As the reference cavity drifts, this difference becomes nonzero, and a control loop is used to adjust the AOM frequencies every 215\,s to keep the laser locked to the atomic resonance. The PID parameters are optimized to minimize excursions of the difference of this two-point measurement.

\begin{figure}[htb]
    \centering
    \includegraphics[width=\hsize]{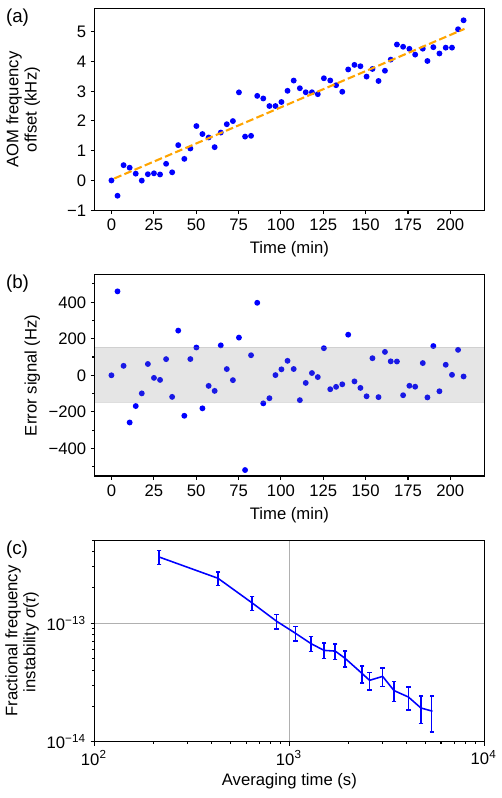}
    \caption{Stabilizing the laser's frequency. (a) Frequency offsets applied to the AOMs during lock (blue data), compensating for the slow linear drift (dashed orange line) of the reference cavity. (b) Error signal derived from interrogation at two frequencies on opposite sides of the atomic resonance. The rms value is about 150\,Hz (grey shaded region). (c) Overlapping Allan deviation of the error signal, relative to the optical transition frequency $\nu_0$.}
    \label{fig3}
\end{figure}

Fig.~\ref{fig3} shows a demonstration of this locking method over a duration of 3.5 hours. As the reference cavity slowly drifts away, the control loop can keep the laser frequency on resonance with the atomic signal. The rms scatter of error signal around the mean is about $\SI{150}{\Hz}$.

In Fig.~\ref{fig3}(c), the overlapping Allan deviation (ADEV) is depicted for the normalized frequency error signal of the lock. The slope shows a behavior of $1/\tau$, which is consistent with white or flicker phase modulation noise~\cite{Riley2008}. The fractional frequency instability therefore decreases inversely with averaging time over the measurement period.

A mild increase in the waist of the laser beams would reduce the linewidth of the two peaks even further, thereby increasing the steepness of the slopes and allowing us to stabilize the laser to only one of the recoil components. This would render the method entirely independent of potential fluctuations in the ratio of peak heights.

\section{Isotope shifts}

Calcium is a unique element in that it possesses a chain of five stable even-even nuclei between two doubly-magic nuclei: \isotope[40]{Ca}, \isotope[42]{Ca}, \isotope[44]{Ca}, \isotope[46]{Ca}, and \isotope[48]{Ca}. The natural abundance of these isotopes ranges from $96.941\%$ for \isotope[40]{Ca} to $0.004\%$ for \isotope[46]{Ca}. Highly precise isotope shift measurements have been performed with neutral atoms as well as with singly and highly charged ions \cite{Röser2024,Gebert2015,Knollmann2019,Chang2024,Rehbehn2021,Solaro2020,Wilzewski2025}, partially in search for signatures of ``new'' physics \cite{Berengut2020}. Recent sub-Hz measurements in Ca$^{14+}$, combined with Ca$^+$ data, have revealed a pronounced nonlinearity in the calcium King plot, at a significance of approximately $10^{3}\,\sigma$, with contributions from higher-order mass effects and nuclear polarization~\cite{Wilzewski2025}.

Here, we perform a measurement of the isotope shifts between \isotope[40]{Ca} and the isotopes \isotope[42]{Ca} (natural abundance: $0.647\%$), \isotope[44]{Ca} ($2.086\%$), and \isotope[48]{Ca} ($0.187\%$)~\cite{de_Laeter2003}. These measurements are performed at an elevated temperature to increase the density of the low-abundance isotopes and thereby increase the signal strength. To prevent coating of the viewports, we also increase the Ar buffer gas pressure to about $1\times 10^{-3}\,$mbar. 
For these measurements, the pump and probe beams are set to the same peak intensity of $\SI{110\pm11}{\mu\W/\cm^2}$, corresponding to a power of $\SI{345\pm 5}{\mu\W}$ per beam.

For otherwise identical parameters, we perform scans of $100\,$kHz width and a step size of $2\,$kHz across the resonances, and toggle between isotopes. The results, which are in agreement with previous measurements \cite{Bergmann1980}, are given in Tab.~\ref{tab.1}. In the following, we briefly discuss the relevant shifts and uncertainties.

%table with isotope shift values
\begin{table}[b]
    %\centering
    \caption{Isotope shifts on the 657-nm transition, all values given in $\si{\MHz}$.}
    \begin{ruledtabular}
    \renewcommand{\arraystretch}{1.25}
    \begin{tabular}{ccr}
       Isotope shift  & This work & Ref.~\cite{Bergmann1980}\\ \hline
       \isotope[40]{Ca} - \isotope[42]{Ca}   & $\SI{509.1821 \pm 0.0024}{}$ & $\SI{509.5 \pm 0.3}{}$ \\
       \isotope[40]{Ca} - \isotope[44]{Ca}   & $\SI{995.9457 \pm 0.0010}{}$ & $\SI{996.2 \pm 0.5}{}$ \\
       \isotope[40]{Ca} - \isotope[48]{Ca}   & $\SI{1922.5150 \pm 0.0030}{}$\,\,\, & $\SI{1922.5 \pm 0.8}{}$ 
    \end{tabular}
    \end{ruledtabular}
    \label{tab.1}
\end{table}

\textit{Statistical uncertainty ---} The statistical uncertainty of the frequency difference between two isotopes depends on their abundance and ranges between $0.9\,$kHz for the \isotope[40]{Ca} -- \isotope[44]{Ca} pair and $3\,$kHz for the \isotope[40]{Ca} -- \isotope[48]{Ca} pair.

\textit{Stability and reproducibility ---}
The reference cavity shows a stable drift of about $400\,$mHz/s, which is corrected for. The cavity linewidth is about 80\,kHz, and a potential instability of the lock point would lead to an instability of the measured frequency. We perform a series of scans across the \isotope[40]{Ca} resonance, and, under identical conditions, find the reproducibility to be better than $120\,$Hz.

\textit{AC Stark shifts ---} Using the transition of the most abundant isotope \isotope[40]{Ca} as compared to the de-drifted reference cavity, we determine the magnitude of the AC Stark shift as $\SI{10.4}{\Hz/(\mu\W /\cm^2)}$. We expect this shift to be identical for all isotopes, but estimate residual intensity fluctuation as $1\%$, which adds $20\,$Hz to the uncertainty budget.

\textit{Pressure shift ---} We model Ca-Ar collisional frequency shifts, assuming a Lennard-Jones-like potential following Ref.~\cite{Hindmarsch1973}, depending on the different isotope masses. We set and monitor the argon buffer gas pressure to an uncertainty of about 5\%, which corresponds to an uncertainty of about $300\,$Hz.

\textit{Second-order Doppler ---} The relativistic second-order Doppler effect, given by $\Delta \nu_{2nd} = - \nu_0^A \langle v_{A}^2\rangle/(2\, c^2)$~\cite{Demtröder2015}, perturbs the measured isotope shifts. Second-order Doppler shifts depend on the mean squared thermal velocity $\langle v_A^2\rangle$ and therefore on the isotope masses, which is corrected for each measured isotope shift. Uncertainties from oven temperature fluctuations are well below $\sim100\,$Hz.

Based on a recent analysis of isotope shifts in the calcium system \cite{Wilzewski2025}, we do not expect deviations from the King linearity at the kHz-level of uncertainties in this study. We can therefore employ a King analysis to validate our measurements.

In brief, the isotope shift $\delta \nu_i^{AA'}$ between two isotopes $A,A'$ consists of the mass shift $K_i\mu^{AA'}$ with $\mu^{AA'} = 1/m^{A} - 1/m^{A'}$, the field shift $F_i \delta \langle r^2 \rangle ^{AA'}$ with the mean squared charge radius  difference of the isotopes' nuclei, and potential non-linear terms,
\begin{equation}
    \delta \nu_i^{AA'} = K_i\mu^{AA'} + F_i \delta \langle r^2 \rangle ^{AA'} + \text{non.lin.}
\end{equation}
For our analysis, the ratios of nuclear isotope masses $m^{A}$ were taken from Ref.~\cite{Wilzewski2025}, and the absolute \isotope[40]{Ca} mass was taken from Ref.~\cite{Wang2021}.

The difference in charge radii $\delta \langle r^2 \rangle ^{AA'}$ can be eliminated by comparing two different transitions ($i,j$) and correcting for the mass shift $\delta \overline{\nu}_{j}^{AA'} = \delta\nu_{j}^{AA'} / \mu^{AA'}$, which results in the expression of the King linearity \cite{Berengut2018}
\begin{equation}
    \delta \overline{\nu}_{j}^{AA'} = K_{ji} + F_{ji}\delta \overline{\nu}_{i}^{AA'} + \text{non.lin.,}
\end{equation}
where $F_{ji} = F_{j}/F_{i}$ and $K_{ji} = K_{j} - F_{ji} \cdot K_{i}$ are coefficients specific to a certain transition.

%picture of king-plot
\begin{figure}[t]
   \centering
   \includegraphics[width=\hsize]{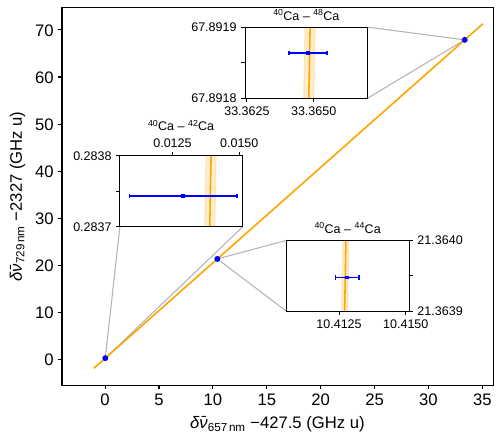}
      \caption{King plot constructed from data of the $4s^2 \,^{1}\text{S}_{0} \, \rightarrow\,4s4p\,^{3}\text{P}_{1}$ transition at $\SI{657}{\nm}$ of this work combined with data of the $4s \,^{2}\text{S}_{1/2} \, \rightarrow\,3d\,^{2}\text{D}_{5/2}$ transition in Ca${}^+$ at $\SI{729}{\nm}$ from Ref.~\cite{Wilzewski2025}.}
         \label{fig4}
   \end{figure}

We perform a King analysis by comparing our data with recent data on the well-established 729-nm $4s\,^{2}\text{S}_{1/2} \, \rightarrow\,3d\,^{2}\text{D}_{5/2}$ clock transition in the calcium ion \cite{Wilzewski2025}, using an orthogonal distance regression, which is shown in Fig.~\ref{fig4}. The King linearity holds well within the error bars, which serves to validate our measurements. The electronic parameters are determined to be $K_{ji}=\SI{1460.64\pm0.02}{\GHz\,\times\,{\rm u}}$ and $F_{ji}=\SI{2.0272\pm0.0001}{}$, which results in $K_{657}=\SI{490\pm120}{\GHz\,\times\,{\rm u}}$ and $F_{657}=\SI{-186\pm9}{\MHz / fm^2}$, with the values of $K_{729}$ and $F_{729}$ taken from Ref.~\cite{Wilzewski2025}.

\section{Summary and Outlook}

In summary, we have presented Doppler-free absorption spectroscopy in a hot calcium vapor, where all line broadening mechanisms have been reduced to the level of the recoil splitting. Specifically, transit-time broadening was reduced through a substantial increase in beam sizes, while operation at sufficiently low vapor pressure reduced the collisional broadening. The recoil splitting was measured to $\SI{23.1\pm0.7}{\kHz}$ and agrees with the theoretical value. A pre-stabilized laser is referenced to the atomic resonance and reaches an instability of $3\times10^{-14}$ after one hour of integration. 

Further, the isotope shifts between \isotope[40]{Ca} and \isotope[42,44,48]{Ca} of the 657-nm intercombination line were measured and improved previously available values by two orders of magnitude. A King analysis with another well-established transition was ``turned around'' to validate the accuracy of the isotope shifts determined here. However, the kHz-level uncertainty reached in this study is not competitive with other approaches \cite{Wilzewski2025} and does not contribute to the global analysis of isotope shifts in the calcium system.

An improved setup might use even larger beams to reduce the observed linewidths further, allowing for a pronounced separation of the two peaks. This approach can readily be adapted to all other elements and molecules with transition linewidths in the range of 10\,kHz and below.

\section*{Acknowledgements}

We acknowledge fruitful discussions with, and experimental support by, F.~Wenger, D.~Röser, L.~Möller, A.~Hamer, G.~Enzian, T.~Groh, and H.~Kessler. Financial support from DFG through the Cluster of Excellence ML4Q (EXC2004/1 – 390534769) and projects 496941189 and INST 217/978-1 FUGG, as well as from BMBF (project 13N16371 QuantumGuide), is gratefully acknowledged. Experimental data will be made available upon reasonable request.

\bibliography{references.bib}

@PREAMBLE{
 "\providecommand{\noopsort}[1]{}" 
 # "\providecommand{\singleletter}[1]{#1}%" 
}

@BOOK{Demtröder2015,
   author       = {Wolfgang Demtröder},
   year         = 2015,
   title        = {Laser Spectroscopy},
   volume       = "2",
   publisher    = {Springer Berlin, Heidelberg},
   edition      =  "6"
}

@BOOK{Demtröder2008,
   author       = {Wolfgang Demtröder},
   year         = 2008,
   title        = {Laser Spectroscopy},
   volume       = "1",
   publisher    = {Springer Berlin, Heidelberg},
   edition      =  "4"
}

@BOOK{Foot2005,
   author       = {Christopher J. Foot},
   year         = 2005,
   title        = {Atomic Physics},
   publisher    = {Oxford University Press}
}

@article{Hall1976,
  title = {{Direct Optical Resolution of the Recoil Effect Using Saturated Absorption Spectroscopy}},
  author = {Hall, J. L. and Bord\'e, C. J. and Uehara, K.},
  journal = {Phys. Rev. Lett.},
  volume = {37},
  issue = {20},
  pages = {1339--1342},
  numpages = {0},
  year = {1976},
  month = {Nov},
  publisher = {American Physical Society},
  doi = {10.1103/PhysRevLett.37.1339},
  url = {https://link.aps.org/doi/10.1103/PhysRevLett.37.1339}
}

@article{Hu2022,
  title = {{Observation of photon recoil effects in single-beam absorption spectroscopy with an ultracold strontium gas}},
  author = {Hu, F. and Tan, C. and Jiang, Y. and  Weidemüller, M. and Zhu, B.},
  journal = {Chinese Phys. B },
  volume = {31},
  number = {1},
  pages = {016702},
  year = {2022}
}

@article{Barger1979,
    author = {Barger, R. L. and Bergquist, J. C. and English, T. C. and Glaze, D. J.},
    title = {{Resolution of photon‐recoil structure of the 6573‐Å calcium line in an atomic beam with optical Ramsey fringes}},
    journal = {Applied Physics Letters},
    volume = {34},
    number = {12},
    pages = {850-852},
    year = {1979},
    month = {06},
    issn = {0003-6951},
    doi = {10.1063/1.90690},
    url = {https://doi.org/10.1063/1.90690}
}

@article{Degenhardt2005,
  title = {{Calcium optical frequency standard with ultracold atoms: Approaching ${10}^{\ensuremath{-}15}$ relative uncertainty}},
  author = {Degenhardt, Carsten and Stoehr, Hardo and Lisdat, Christian and Wilpers, Guido and Schnatz, Harald and Lipphardt, Burghard and Nazarova, Tatiana and Pottie, Paul-Eric and Sterr, Uwe and Helmcke, J\"urgen and Riehle, Fritz},
  journal = {Phys. Rev. A},
  volume = {72},
  issue = {6},
  pages = {062111},
  numpages = {17},
  year = {2005},
  month = {Dec},
  publisher = {American Physical Society},
  doi = {10.1103/PhysRevA.72.062111},
  url = {https://link.aps.org/doi/10.1103/PhysRevA.72.062111}
}

@article{Hindmarsch1973,
title = {{Collision broadening of spectral lines by neutral atoms}},
journal = {Progress in Quantum Electronics},
volume = {2},
pages = {141-214},
year = {1973},
issn = {0079-6727},
doi = {https://doi.org/10.1016/0079-6727(73)90005-0},
url = {https://www.sciencedirect.com/science/article/pii/0079672773900050},
author = {W.R. Hindmarsh and Judith M. Farr}
}

@article{Fortier2006,
  title = {{Kilohertz-Resolution Spectroscopy of Cold Atoms with an Optical Frequency Comb}},
  author = {Fortier, T. M. and Le Coq, Y. and Stalnaker, J. E. and Ortega, D. and Diddams, S. A. and Oates, C. W. and Hollberg, L.},
  journal = {Phys. Rev. Lett.},
  volume = {97},
  issue = {16},
  pages = {163905},
  numpages = {4},
  year = {2006},
  month = {Oct},
  publisher = {American Physical Society},
  doi = {10.1103/PhysRevLett.97.163905},
  url = {https://link.aps.org/doi/10.1103/PhysRevLett.97.163905}
}

@article{Röser2024,
  title = {{Isotope-shift measurement of the 423-nm transition in neutral Ca}},
  author = {R\"oser, David and M\"oller, Lukas and Ke\ss{}ler, Hans and Stellmer, Simon},
  journal = {Phys. Rev. A},
  volume = {110},
  issue = {3},
  pages = {032809},
  numpages = {7},
  year = {2024},
  month = {Sep},
  publisher = {American Physical Society},
  doi = {10.1103/PhysRevA.110.032809},
  url = {https://link.aps.org/doi/10.1103/PhysRevA.110.032809}
}

@article{Wilpers2007,
doi = {10.1088/0026-1394/44/2/005},
url = {https://doi.org/10.1088/0026-1394/44/2/005},
year = {2007},
month = {mar},
publisher = {},
volume = {44},
number = {2},
pages = {146},
author = {Wilpers, G and Oates, C W and Diddams, S A and Bartels, A and Fortier, T M and Oskay, W H and Bergquist, J C and Jefferts, S R and Heavner, T P and Parker, T E and Hollberg, L},
title = {{Absolute frequency measurement of the neutral $^{40}$Ca optical frequency standard at 657 nm based on microkelvin atoms}},
journal = {Metrologia}
}

@article{Black2001,
    author = {Black, Eric D.},
    title = {{An introduction to Pound–Drever–Hall laser frequency stabilization}},
    journal = {American Journal of Physics},
    volume = {69},
    number = {1},
    pages = {79-87},
    year = {2001},
    month = {01},
    issn = {0002-9505},
    doi = {10.1119/1.1286663},
    url = {https://doi.org/10.1119/1.1286663},
}

@article{Erickson2005,
    author = {Erickson, Christopher J. and Neyenhuis, Brian and Durfee, Dallin S.},
    title = {{High-temperature calcium vapor cell for spectroscopy on the 4s${}^2$ ${}^1$S${}_0$ – 4s4p ${}^1$P${}_3$ intercombination line}},
    journal = {Review of Scientific Instruments},
    volume = {76},
    number = {12},
    pages = {123110},
    year = {2005},
    month = {12},
    issn = {0034-6748},
    doi = {10.1063/1.2148992},
    url = {https://doi.org/10.1063/1.2148992},  
}

@article{Honig1969,
    author = {Honig, R. E. and Kramer, D. A.},
    title = {{Vapor pressure data for the solid and liquid elements}},
    journal = {RCA review},
    volume = {30},
    year = {1969},
    pages = {285},
}

@article{Alcock1984,
author = {C. B. Alcock and V. P. Itkin and M. K. Horrigan},
title = {{Vapour Pressure Equations for the Metallic Elements: 298–2500K}},
journal = {Canadian Metallurgical Quarterly},
volume = {23},
number = {3},
pages = {309--313},
year = {1984},
publisher = {Taylor \& Francis},
doi = {10.1179/cmq.1984.23.3.309}
}

@article{Olson2019,
  title = {{Ramsey-Bord\'e Matter-Wave Interferometry for Laser Frequency Stabilization at ${10}^{\ensuremath{-}16}$ Frequency Instability and Below}},
  author = {Olson, Judith and Fox, Richard W. and Fortier, Tara M. and Sheerin, Todd F. and Brown, Roger C. and Leopardi, Holly and Stoner, Richard E. and Oates, Chris W. and Ludlow, Andrew D.},
  journal = {Phys. Rev. Lett.},
  volume = {123},
  issue = {7},
  pages = {073202},
  numpages = {6},
  year = {2019},
  month = {Aug},
  publisher = {American Physical Society},
  doi = {10.1103/PhysRevLett.123.073202},
  url = {https://link.aps.org/doi/10.1103/PhysRevLett.123.073202}
}

@article{de_Laeter2003,
author = {J.R. de Laeter and J.K. Böhlke and P. {De Bièvre} and H. Hidaka and H.S. Peiser and K.J.R. Rosman and P.D.P. Taylor},
title = {{Atomic weights of the elements: Review 2000}},
journal = {Pure Appl. Chem.},
volume = {75},
number = {6},
pages = {683--800},
year = {2003},
publisher = {IUPAC},
url = {http://dx.doi.org/10.1351/pac200375060683}
}

@article{Bergmann1980,
author = {E. Bergmann and P. Bopp and Ch. Dorsch and J. Kowalski and F. Träger and G. zu Putlitz},
title = {{Nuclear charge distribution of eight Ca-nuclei by laser spectroscopy}},
journal = {Z Physik A},
volume = {294},
number = {4},
pages = {319-322},
year = {1980},
publisher = {Springer Nature},
url = {https://doi.org/10.1007/BF01434139}
}

@article{Wilzewski2025,
  title = {{Nonlinear Calcium King Plot Constrains New Bosons and Nuclear Properties}},
  author = {Wilzewski, Alexander and Spie\ss{}, Lukas J. and Wehrheim, Malte and Chen, Shuying and King, Steven A. and Micke, Peter and Filzinger, Melina and Steinel, Martin R. and Huntemann, Nils and Benkler, Erik and Schmidt, Piet O. and Huber, Luca I. and Flannery, Jeremy and Matt, Roland and Stadler, Martin and Oswald, Robin and Schmid, Fabian and Kienzler, Daniel and Home, Jonathan and {Aude Craik}, Diana P. L. and Door, Menno and Eliseev, Sergey and Filianin, Pavel and Herkenhoff, Jost and Kromer, Kathrin and Blaum, Klaus and Yerokhin, Vladimir A. and Valuev, Igor A. and Oreshkina, Natalia S. and Lyu, Chunhai and Banerjee, Sreya and Keitel, Christoph H. and Harman, Zolt\'an and Berengut, Julian C. and Viatkina, Anna and Gilles, Jan and Surzhykov, Andrey and Rosner, Michael K. and Crespo L\'opez-Urrutia, Jos\'e R. and Richter, Jan and Mariotti, Agnese and Fuchs, Elina},
  journal = {Phys. Rev. Lett.},
  volume = {134},
  issue = {23},
  pages = {233002},
  numpages = {10},
  year = {2025},
  month = {Jun},
  publisher = {American Physical Society},
  doi = {10.1103/PhysRevLett.134.233002},
  url = {https://link.aps.org/doi/10.1103/PhysRevLett.134.233002}
}

@article{Knollmann2019,
  title = {{Part-per-billion measurement of the $4{\phantom{\rule{0.16em}{0ex}}}^{2}{S}_{1/2}\ensuremath{\rightarrow}3{\phantom{\rule{0.16em}{0ex}}}^{2}{D}_{5/2}$ electric-quadrupole-transition isotope shifts between $^{42,44,48}\mathrm{Ca}^{+}$ and $^{40}\mathrm{Ca}^{+}$}},
  author = {Knollmann, Felix W. and Patel, Ashay N. and Doret, S. Charles},
  journal = {Phys. Rev. A},
  volume = {100},
  issue = {2},
  pages = {022514},
  numpages = {9},
  year = {2019},
  month = {Aug},
  publisher = {American Physical Society},
  doi = {10.1103/PhysRevA.100.022514},
  url = {https://link.aps.org/doi/10.1103/PhysRevA.100.022514}
}

@article{Chang2024,
  title = {{Systematic-free limit on new light scalar bosons via isotope-shift spectroscopy in Ca$^{+}$}},
  author = {Chang, Timothy T. and Awazi, Bless Bah and Berengut, Julian C. and Fuchs, Elina and Doret, S. Charles},
  journal = {Phys. Rev. A},
  volume = {110},
  issue = {3},
  pages = {L030801},
  numpages = {6},
  year = {2024},
  month = {Sep},
  publisher = {American Physical Society},
  doi = {10.1103/PhysRevA.110.L030801},
  url = {https://link.aps.org/doi/10.1103/PhysRevA.110.L030801}
}

@article{Berengut2018,
  title = {{Probing New Long-Range Interactions by Isotope Shift Spectroscopy}},
  author = {Berengut, Julian C. and Budker, Dmitry and Delaunay, C\'edric and Flambaum, Victor V. and Frugiuele, Claudia and Fuchs, Elina and Grojean, Christophe and Harnik, Roni and Ozeri, Roee and Perez, Gilad and Soreq, Yotam},
  journal = {Phys. Rev. Lett.},
  volume = {120},
  issue = {9},
  pages = {091801},
  numpages = {7},
  year = {2018},
  month = {Feb},
  publisher = {American Physical Society},
  doi = {10.1103/PhysRevLett.120.091801},
  url = {https://link.aps.org/doi/10.1103/PhysRevLett.120.091801}
}

@article{Berengut2020,
  title = {{Generalized King linearity and new physics searches with isotope shifts}},
  author = {Berengut, Julian C. and Delaunay, C\'edric and Geddes, Amy and Soreq, Yotam},
  journal = {Phys. Rev. Res.},
  volume = {2},
  issue = {4},
  pages = {043444},
  numpages = {11},
  year = {2020},
  month = {Dec},
  publisher = {American Physical Society},
  doi = {10.1103/PhysRevResearch.2.043444},
  url = {https://link.aps.org/doi/10.1103/PhysRevResearch.2.043444}
}

@article{Wang2021,
doi = {10.1088/1674-1137/abddaf},
url = {https://doi.org/10.1088/1674-1137/abddaf},
year = {2021},
month = {mar},
publisher = {Chinese Physical Society and the Institute of High Energy Physics of the Chinese Academy of Sciences and the Institute of Modern Physics of the Chinese Academy of Sciences and IOP Publishing Ltd},
volume = {45},
number = {3},
pages = {030003},
author = {Wang, Meng and Huang, W.J. and Kondev, F.G. and Audi, G. and Naimi, S.},
title = {{The AME 2020 atomic mass evaluation (II). Tables, graphs and references}},
journal = {Chinese Physics C},
}

@misc{Riley2008,
  author = {William Riley and David Howe},
  title = {{Handbook of Frequency Stability Analysis}},
  year = {2008},
  month = {2008-07-01 00:07:00},
  publisher = {Special Publication (NIST SP), National Institute of Standards and Technology, Gaithersburg, MD},
  url = {https://tsapps.nist.gov/publication/get_pdf.cfm?pub_id=50505},
}

@article{Gebert2015,
  title = {{Precision Isotope Shift Measurements in Calcium Ions Using Quantum Logic Detection Schemes}},
  author = {Gebert, Florian and Wan, Yong and Wolf, Fabian and Angstmann, Christopher N. and Berengut, Julian C. and Schmidt, Piet O.},
  journal = {Phys. Rev. Lett.},
  volume = {115},
  issue = {5},
  pages = {053003},
  numpages = {5},
  year = {2015},
  month = {Jul},
  publisher = {American Physical Society},
  doi = {10.1103/PhysRevLett.115.053003},
  url = {https://link.aps.org/doi/10.1103/PhysRevLett.115.053003}
}

@article{Solaro2020,
  title = {{Improved Isotope-Shift-Based Bounds on Bosons beyond the Standard Model through Measurements of the ${^{2}\mathrm{D}}_{3/2}\ensuremath{-}{^{2}\mathrm{D}}_{5/2}$ Interval in ${\mathrm{Ca}}^{+}$}},
  author = {Solaro, Cyrille and Meyer, Steffen and Fisher, Karin and Berengut, Julian C. and Fuchs, Elina and Drewsen, Michael},
  journal = {Phys. Rev. Lett.},
  volume = {125},
  issue = {12},
  pages = {123003},
  numpages = {6},
  year = {2020},
  month = {Sep},
  publisher = {American Physical Society},
  doi = {10.1103/PhysRevLett.125.123003},
  url = {https://link.aps.org/doi/10.1103/PhysRevLett.125.123003}
}

@article{Rehbehn2021,
  title = {{Sensitivity to new physics of isotope-shift studies using the coronal lines of highly charged calcium ions}},
  author = {Rehbehn, Nils-Holger and Rosner, Michael K. and Bekker, Hendrik and Berengut, Julian C. and Schmidt, Piet O. and King, Steven A. and Micke, Peter and Gu, Ming Feng and M\"uller, Robert and Surzhykov, Andrey and Crespo L\'opez-Urrutia, Jos\'e R.},
  journal = {Phys. Rev. A},
  volume = {103},
  issue = {4},
  pages = {L040801},
  numpages = {7},
  year = {2021},
  month = {Apr},
  publisher = {American Physical Society},
  doi = {10.1103/PhysRevA.103.L040801},
  url = {https://link.aps.org/doi/10.1103/PhysRevA.103.L040801}
}
\end{document}